\documentclass[letterpaper]{article} 
\usepackage[preprint]{aaai2027}  
\usepackage[hyphens]{url}  
\usepackage{graphicx} 
\usepackage{natbib}  
\usepackage{caption} 
\usepackage{booktabs}
\title{Faster Is Not Always Greener: Energy of Token Pruning in Omni-Modal LLMs}
\author{Kyeongyoon Lee, Soohwan So, Sungeun Hong}
\affiliations{Sungkyunkwan University, South Korea}

\begin{document}
\maketitle
\begin{abstract}
Token pruning speeds up omni-modal large language models by compressing their long audio and visual inputs. However, faster inference does not always use less energy, and pruning can turn correct answers into wrong ones. We account for accuracy by measuring GPU energy per correct answer. Tokens are pruned before and inside the decoder of Qwen2.5-Omni-7B. In video question answering, 4-bit weights alone save memory but use more energy per question than 16-bit weights. With the same weights, two-stage pruning lowers accuracy in both 4-bit formats. It still cuts energy per correct answer by about 35\%. We also serve 16 active requests in vLLM on the H100 with 16-bit weights. Here, pruning only before the decoder maximizes throughput. Two-stage pruning instead minimizes energy per request, using 39.3\% less than no pruning. The fastest configuration is not the most energy-efficient, so energy needs to be measured directly.
\end{abstract}

\section{Introduction}
Faster inference does not always use less energy. Energy depends on how long a GPU runs and how much power it draws. A change that saves time can therefore still raise energy. Splitting a model across two GPUs, for example, can lower latency while raising total energy \citep{energyconsider}. Energy matters because its supply can limit generative AI services as demand grows \citep{mlenergy}.

Long videos yield many audio-visual tokens \citep{qwen25omni}. Models use the question to locate relevant moments or give them more weight \citep{hmmm,qatiger}. Token compression shortens the input by merging tokens across frames \citep{dycoke,holitom}, selecting key tokens \citep{omnimac,zooprune} or pruning inside the decoder \citep{fastv}.

Layer sharing \citep{brt} and model merging \citep{symerge} can reduce storage. Quantization uses fewer bits for task vectors \citep{tvq}, weights \citep{gptq,awq} or cached tokens \citep{r2omni}. It can also complement pruning \citep{nvila,quota}. Other work reports speed and memory use \citep{gain} and captioning latency \citep{tspnet}.

Pruning can also turn correct answers into wrong ones. For the same total energy, each correct answer costs more. Prior work measures energy per generation \citep{mlenergy}, reports it with accuracy \citep{langenergy} or measures energy per correct answer \citep{yangenergy}. We ask when pruning lowers energy per correct answer.

\begin{figure}[t]
\centering
\includegraphics[width=\columnwidth]{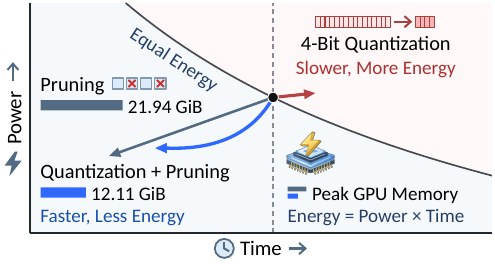}
\caption{Time per question and mean GPU power relative to unpruned BF16 (Table~\ref{tab:energy}). The curve marks equal energy per question. Pruning lowers energy with or without AWQ.}\label{fig:teaser}

\end{figure}

To measure each stage separately, we use A-PACK \citep{apack}, a training-free method that prunes tokens before the decoder (\textit{Stage 1}) and inside it (\textit{Stage 2}). On Qwen2.5-Omni, it retained the most accuracy on average among the methods compared across four benchmarks, including Daily-Omni \citep{dailyomni}. Figure~\ref{fig:teaser} shows video question answering on an H100 GPU, starting from the unpruned 16-bit model (\textit{Full}). The red arrow shows 4-bit activation-aware weight quantization (AWQ) alone. The curved arrow adds both pruning stages (\textit{Both}). Pruning reduces both time and power at fixed precision.

We report three findings. First, pruning lowers energy per correct answer in all three weight formats. In video question answering, 4-bit weights alone save memory but not energy. Second, the fastest configuration is not the most energy-efficient. With 16-bit weights and multiple active requests in vLLM \citep{vllm}, pruning only before the decoder maximizes throughput. Adding \textit{Stage 2} is slower but uses the least energy per request, because power falls proportionally more than throughput. Third, pruning reduces caption similarity to annotated events.

\section{Method}
\label{sec:method}
\begin{figure}[t]
\centering
\includegraphics[width=\columnwidth]{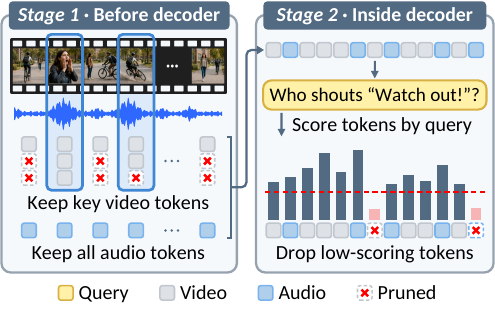}
\caption{Two-stage pruning in A-PACK, adapted from Figure~3 of \citet{apack}. \textit{Stage 1} keeps all audio tokens and selects diverse video tokens from the first frame of each segment. It then keeps tokens that differ most from their counterparts in that frame. \textit{Stage 2} removes audio and video tokens that receive little attention from the last query token.}\label{fig:method}
\end{figure}

An omni-modal model answers a question about a video in two steps. Encoders first turn the video frames and audio into tokens, the small units that the model reads. The decoder then reads these tokens together with the question, a step called prefill. It then generates the answer one token at a time. A long video produces many tokens, but many repeat earlier frames or have little to do with the question. Token pruning removes such tokens, so the decoder has less~to~compute~(Figure~\ref{fig:method}).

Less computation does not guarantee less energy. The energy used for a question is its processing time multiplied by the mean power. Power is the rate at which the GPU uses energy. With 4-bit AWQ weights (Table~\ref{tab:energy}), a question with the full prompt takes 555~ms at 548~W, or 304.22~J. Pruning lowers both factors, to 418~ms and 448~W, so energy falls to 187.28~J. This percentage drop exceeds that in time alone. If power rose instead, the saving would shrink or even turn into an increase. We therefore measure energy directly. We also track accuracy, because pruning can lower it.

\subsection{Pruning before and inside the Decoder}
The first pruning stage removes repeated video content before the decoder. The second uses the decoder's own attention to remove what matters least for the answer. We use A-PACK \citep{apack}, which needs no training and leaves the model weights unchanged. Its second stage can be turned off without changing which tokens the first stage keeps. This isolates what the second stage adds. We compare three configurations on the same prompts. \textit{Full} passes the entire prompt to the decoder, \textit{Stage 1} prunes only before it, and \textit{Both} uses both stages.

\textit{Stage 1} prunes only video. Video frames account for most of the input tokens in our question-answering runs. Audio carries more task-relevant information per token \citep{apack}, so all audio tokens are kept. The number of video tokens kept per frame depends on how relevant its segment is to the question. It also depends on how closely audio and visual features change together across three neighboring frames. When this alignment is weak, direct audio-visual similarity supplements it. From the first frame of each segment, \textit{Stage 1} keeps a diverse set of tokens. From later frames, it keeps the tokens that differ most from those at the same position in the first frame. This keeps new content and drops repetition. \textit{Stage 1} aims to keep 35\% of audio-visual tokens.

\textit{Stage 2} prunes both audio and video tokens inside the decoder, which processes its input through 28 layers in sequence. By the middle layers, the decoder has combined audio, video and the question. Its attention, which indicates how strongly one token draws on another, then shows which tokens matter for the answer. Pruning runs in the last 14 layers, with indices 14 to 27. Each layer scores the remaining audio and video tokens by attention from the last prompt token. It then removes the lowest 15\%. All text tokens remain. Each successive layer therefore receives fewer audio-visual tokens. \textit{Stage 1} thus shortens the input to every layer, but \textit{Stage 2} only to later layers. They can thus change time and power by different amounts. The decoder stores the tokens it has read in the key-value (KV) cache. \textit{Stage 2} does not lower peak cache memory because vLLM keeps each request's \textit{Stage 1} cache blocks until completion.

Pruning shortens only part of the total work. We estimate the cost of prefill in floating-point operations (FLOPs), a count of arithmetic steps. A layer with $n$ tokens takes $4nd^2+2n^2d+2ndm$ \citep{holitom}. In the 7B text decoder, hidden width is $d=3{,}584$ and intermediate width is $m=18{,}944$. Over all layers, the two stages target 25\% of full prefill FLOPs in every weight format. This estimate ignores memory movement, GPU power and the encoders, so it cannot replace an energy measurement. For example, the model processes every frame through the visual encoder before it selects tokens. Pruning thus reduces decoder work but leaves the cost of the visual encoder unchanged.

\subsection{Energy per Correct Answer}
A configuration that uses little energy but often answers wrongly is not efficient. We therefore divide the energy spent on all questions, including those answered wrongly, by the number of correct answers. Configuration $X$ answers $N$ questions one at a time with accuracy $a_X$. It uses total GPU energy $E_X$ over time $T_X$. Mean power is $\bar W_X=E_X/T_X$ and mean time per question is $t_X=T_X/N$. Energy per question $e_X$ and energy per correct answer $q_X$ are then
\begin{equation}
e_X=\bar W_X t_X,\qquad q_X=\frac{E_X}{N a_X}=\frac{e_X}{a_X}.
\label{eq:energy}
\end{equation}
For full ($f$) and pruned ($p$) prompts, $q_p<q_f$ holds when
\begin{equation}
1-\frac{e_p}{e_f} > 1-\frac{a_p}{a_f}.
\label{eq:savings}
\end{equation}
Both sides of Eq.~(\ref{eq:savings}) compare relative changes. With AWQ, accuracy falls from 61.54\% to 58.53\% (Table~\ref{tab:energy}). Relative to the original accuracy, this is a loss of $(61.54-58.53)/61.54 \approx 4.9\%$. The energy saving per question is much larger at 38.4\% (Figure~\ref{fig:energy}). After accounting for the drop in accuracy, the cost per correct answer falls from 494.35 to 319.98~J (Table~\ref{tab:energy}). This saves 35.3\% (Figure~\ref{fig:energy}).

A saving per correct answer can still come at an unacceptable loss of accuracy. We first restrict the comparison to configurations that meet the application's accuracy requirement. We then rank the remaining options by energy per correct answer \citep{yangenergy}.

\subsection{Energy per Request under Load}
A GPU often handles several requests at once, and their processing times overlap. Multiplying each request's latency by the power of the entire GPU would count the same energy repeatedly. For example, two requests processed together for one second share the energy used in that second. We therefore divide the energy of a whole run by the number of completed requests. Suppose $N$ requests complete in time $T$ with total energy $E$. Throughput, the number of requests completed per second, is $R=N/T$, and mean power is $\bar W=E/T$. Energy per request is then
\begin{equation}
\frac{E}{N}=\frac{E/T}{N/T}=\frac{\bar W}{R}.
\label{eq:completion}
\end{equation}
Energy per request falls when power drops by a larger percentage than throughput. A slower configuration can thus still use less energy per request. Load itself affects how many tokens are generated per joule \citep{onewlaw}. We therefore compare configurations at the same number of active requests and fixed output length. We do not score these outputs, so these tests measure cost but not quality.

\section{Experiments}
We study how pruning affects energy use across weight formats and request loads, and then in video captioning.

\subsection{Settings}
\paragraph{Question answering.}
We evaluate Qwen2.5-Omni-7B \citep{qwen25omni} on 1,196 multiple-choice questions from 684 Daily-Omni videos \citep{dailyomni} with up to 128 frames each. We score the first choice generated for each question. We compare \textit{Full}, \textit{Stage 1} and \textit{Both} with bfloat16 (BF16), 4-bit AWQ \citep{awq} and 4-bit NormalFloat 4 (NF4) \citep{nf4}. AWQ and NF4 quantize the same decoder projections. The encoders, output head and KV cache stay at 16 bits. For each weight format, \textit{Full}, \textit{Stage 1} and \textit{Both} use the same libraries. NF4 uses bitsandbytes and an earlier FlashAttention release than BF16 and AWQ, which can affect comparisons across formats.

\begin{table}[t]
\centering
\small
\setlength{\tabcolsep}{2.5pt}
\begin{tabular*}{\columnwidth}{@{\extracolsep{\fill}}lcrrrrrr@{}}
\toprule
\multicolumn{2}{@{}c}{Method} & \multicolumn{6}{c@{}}{Metric} \\
\cmidrule(r){1-2}\cmidrule(l){3-8}
Weights & Stage & Acc (\%) & ms & W & GiB & J/question & J/correct \\
\midrule
BF16 & \textit{Full} & \textbf{63.13} & 519 & 540 & 24.65 & 280.47 & 444.29 \\
BF16 & \textit{Stage 1} & 59.11 & 381 & 434 & 22.35 & 165.43 & 279.86 \\
BF16 & \textit{Both} & 59.28 & \textbf{379} & \textbf{433} & \textbf{21.94} & \textbf{164.11} & \textbf{276.84} \\
\midrule
AWQ & \textit{Full} & \textbf{61.54} & 555 & 548 & 14.82 & 304.22 & 494.35 \\
AWQ & \textit{Stage 1} & 58.61 & \textbf{408} & \textbf{444} & 12.51 & \textbf{181.31} & \textbf{309.34} \\
AWQ & \textit{Both} & 58.53 & 418 & 448 & \textbf{12.11} & 187.28 & 319.98 \\
\midrule
NF4 & \textit{Full} & \textbf{62.71} & 560 & 544 & 15.08 & 304.63 & 485.78 \\
NF4 & \textit{Stage 1} & 57.78 & \textbf{412} & 447 & 12.77 & \textbf{184.17} & 318.77 \\
NF4 & \textit{Both} & 58.11 & 419 & \textbf{441} & \textbf{12.37} & 184.77 & \textbf{317.96} \\
\bottomrule
\end{tabular*}
\caption{Daily-Omni question answering on the H100. GiB denotes peak GPU memory. Bold marks the highest accuracy and lowest costs within each weight format.}\label{tab:energy}
\end{table}

\paragraph{Multiple active requests.}
We keep $C$ requests active in vLLM until the input queue empties. Each run processes 61 AVUT \citep{avut} and 59 Daily-Omni requests in BF16 with 64 output tokens each, after multiple warmup requests. We run the three configurations in all six orders at $C=1$ and $C=16$. We average the percentage savings over these orders. At both loads, vLLM can use 70\% of GPU memory and starts at most one new prompt per scheduling step. We keep the weights at BF16 to study the effect of load.

\paragraph{Energy measurement.}
We measure H100 board energy with the NVIDIA Management Library (NVML) energy counter. We subtract the initial reading from the final one. For each question we measure one generation call, including the encoders but excluding video loading. Under load we measure the entire run from preparing the first input to completing the last request. We exclude energy used by the CPU, host memory and cooling. Savings for the whole system may therefore differ from those for the GPU alone.

\begin{figure}[t]
\centering
\includegraphics[width=0.8\columnwidth]{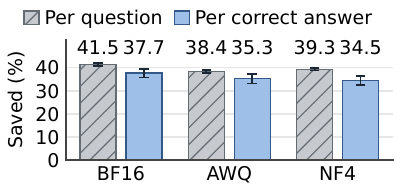}
\caption{Energy savings of \textit{Both} over \textit{Full} with the same weights. Lower accuracy reduces the savings per correct answer in every format. Error bars give 95\% confidence intervals from 10,000 paired resamples of the videos.}\label{fig:energy}
\end{figure}

\subsection{Energy Savings with Quantized Weights}
Without pruning, 4-bit weights save memory but increase energy per question (Table~\ref{tab:energy}, \textit{Full} rows). Peak memory drops from 24.65~GiB with BF16 to 14.82~GiB with AWQ and 15.08~GiB with NF4. Yet energy rises from 280.47~J to 304.22 and 304.63~J, respectively. This is mostly because time grows from 519~ms to 555 and 560~ms. Dequantization and less efficient 4-bit kernels may explain the extra time.

Within each weight format, two-stage pruning saves about 40\% of the energy per question (Figure~\ref{fig:energy}). For example, with AWQ, \textit{Both} uses 187.28~J per question compared with 304.22~J for \textit{Full} (Table~\ref{tab:energy}). Pruning lowers both time and power (Figure~\ref{fig:teaser}), so latency alone understates the saving.

Accounting for accuracy reverses the ranking of AWQ and NF4 by percentage saved (Figure~\ref{fig:energy}). NF4 saves 39.3\% per question versus 38.4\% for AWQ, but loses more accuracy (Table~\ref{tab:energy}). This leaves savings of 34.5\% per correct answer for NF4 and 35.3\% for AWQ. Each percentage uses its own \textit{Full} baseline. With \textit{Both}, NF4 still costs slightly less per correct answer at 317.96~J versus 319.98~J for AWQ (Table~\ref{tab:energy}).

Most of the accuracy loss occurs in \textit{Stage 1} (Table~\ref{tab:energy}). With BF16, accuracy falls from 63.13\% to 59.11\% after \textit{Stage 1} and reaches 59.28\% with \textit{Both}. AWQ shows little further change after the first stage, with accuracies of 61.54\%, 58.61\% and 58.53\%. NF4 accuracy falls from 62.71\% to 57.78\% and then rises to 58.11\% when we add \textit{Stage 2}.

For single questions, most of the energy saving also comes from \textit{Stage 1} (Table~\ref{tab:energy}). With AWQ, energy per question falls from 304.22 to 181.31~J after \textit{Stage 1} but rises to 187.28~J with \textit{Both}. The change with \textit{Stage 2} is smaller for BF16, from 165.43 to 164.11~J, and for NF4, from 184.17 to 184.77~J. The effect on energy per correct answer varies by format. With AWQ, \textit{Stage 1} alone saves the most. With BF16 and NF4, adding \textit{Stage 2} saves slightly more.

The lowest energy cost per correct answer depends on the required accuracy (Table~\ref{tab:energy}). For example, only the three \textit{Full} configurations meet a 60\% target, since the highest accuracy after pruning is 59.28\%. Among these three, BF16 costs the least at 444.29~J per correct answer. At a 58\% target, all configurations except NF4 with \textit{Stage 1} qualify. BF16 with \textit{Both} then offers the lowest cost at 276.84~J per correct answer.

\begin{table}[t]
\centering
\small
\setlength{\tabcolsep}{2.5pt}
\begin{tabular*}{\columnwidth}{@{\extracolsep{\fill}}ccrrrrrr@{}}
\toprule
\multicolumn{2}{@{}c}{Configuration} & \multicolumn{6}{c@{}}{Metric} \\
\cmidrule(r){1-2}\cmidrule(l){3-8}
$C$ & Stage & Time (s) & Req/s & W & J/req & KV (\%) & Saved \\
\midrule
1 & \textit{Full} & 152.71 & 0.786 & 377 & 479.68 & 2.63 & -- \\
1 & \textit{Stage 1} & \textbf{133.93} & \textbf{0.896} & 336 & 375.37 & \textbf{1.21} & 21.7\% \\
1 & \textit{Both} & 138.89 & 0.864 & \textbf{317} & \textbf{367.14} & \textbf{1.21} & \textbf{23.5\%} \\
\midrule
16 & \textit{Full} & 65.27 & 1.839 & 522 & 283.75 & 27.26 & -- \\
16 & \textit{Stage 1} & \textbf{45.59} & \textbf{2.633} & 470 & 178.60 & \textbf{10.08} & 37.1\% \\
16 & \textit{Both} & 50.04 & 2.399 & \textbf{413} & \textbf{172.27} & \textbf{10.08} & \textbf{39.3\%} \\
\bottomrule
\end{tabular*}
\caption{H100 inference with $C$ active requests. Saved is the reduction in J/req from \textit{Full} at the same load. KV is peak cache use. Bold marks the best per column at each load.}\label{tab:absolute}
\end{table}

\subsection{Energy and Throughput by Request Load}
Pruning only before the decoder maximizes throughput at both loads on the H100 (Table~\ref{tab:absolute}). At $C=16$, \textit{Stage 1} completes 2.633 requests per second compared with 1.839 for \textit{Full}. It also draws less power (470 versus 522~W). Processing more requests each second at lower power cuts energy per request from 283.75 to 178.60~J.

Adding \textit{Stage 2} minimizes energy per request at the cost of throughput (Table~\ref{tab:absolute}). At $C=16$, throughput falls from 2.633 to 2.399 requests per second while power falls from 470 to 413~W. Power drops proportionally more than throughput, so energy per request falls from 178.60 to 172.27~J by Eq.~(\ref{eq:completion}). At $C=1$, mean power falls from 336 to 317~W while throughput falls from 0.896 to 0.864 requests per second. Here too, energy per request drops, from 375.37 to 367.14~J.

The percentage saved by pruning grows with load because the unpruned baseline uses less energy per request (Table~\ref{tab:absolute}). With one active request, \textit{Both} saves 23.5\% of 479.68~J. With 16, it saves 39.3\% of 283.75~J. At each load, pruning at both stages saves about 112~J per request relative to \textit{Full}.

\begin{table}[t]
\centering
\small
\begin{tabular*}{\columnwidth}{@{\extracolsep{\fill}}lrrrrr@{}}
\toprule
& \multicolumn{3}{c}{Energy per caption} & \multicolumn{2}{c@{}}{Similarity} \\
\cmidrule(lr){2-4}\cmidrule(l){5-6}
Weights & \textit{Full} (J) & \textit{Both} (J) & Saved & \textit{Full} & \textit{Both} \\
\midrule
BF16 & 1,391.0 & 780.3 & 43.9\% & 0.395 & 0.227 \\
AWQ & \textbf{1,378.3} & \textbf{721.2} & \textbf{47.7\%} & 0.394 & \textbf{0.300} \\
NF4 & 1,401.4 & 786.3 & 43.9\% & \textbf{0.396} & 0.284 \\
\bottomrule
\end{tabular*}
\caption{Captioning on the H100. Pruning lowers energy and event similarity. Bold marks the best per column.}\label{tab:caption}
\end{table}

\subsection{Energy and Quality of Video Captions}
Video captioning tests whether pruning still saves energy when answers are longer. Decoding accounts for most of the energy on the edge devices studied by \citet{zhanedge}. This leaves less room for savings from shorter inputs. On the H100, we caption 32 Daily-Omni videos in up to 128 tokens. We ask for two or three sentences about events and sounds.

Two-stage pruning lowers energy per caption in all three formats (Table~\ref{tab:caption}). AWQ shows the largest saving, from 1,378.3 to 721.2~J per caption (47.7\%). BF16 and NF4 each save 43.9\% relative to their own unpruned models.

Pruning also lowers caption similarity in every format (Table~\ref{tab:caption}). We average the cosine similarity between each caption and its annotated event descriptions using all-MiniLM-L6-v2 embeddings. BF16 drops the most, from 0.395 to 0.227. A caption can describe the right event but attribute a sound to the wrong source. Since similarity cannot reliably identify correct captions, we report it alongside energy per caption.

The extra energy cost of 4-bit weights in question answering does not consistently appear in captioning (Tables~\ref{tab:energy} and~\ref{tab:caption}, \textit{Full} rows). In question answering, AWQ and NF4 use more energy per question than BF16. For captions, however, AWQ averages 1,378.3~J, slightly below BF16 at 1,391.0~J, while NF4 averages 1,401.4~J. Only the vLLM test fixes output length. Since the videos and prompts also differ, we cannot attribute the change to caption length alone.

\section{Conclusion}
Despite lower accuracy, two-stage pruning cuts energy per correct answer by 34.5\% to 37.7\% across all three weight formats (Figure~\ref{fig:energy}). The required accuracy determines whether these savings are useful. For example, only \textit{Full} qualifies at a 60\% accuracy target. At 58\%, the lowest cost per correct answer comes from BF16 with \textit{Both}. Without pruning, 4-bit weights save memory but raise energy per question. Under load, \textit{Stage 1} maximizes throughput but \textit{Both} minimizes energy per request, using 39.3\% less than \textit{Full} with 16 active requests. For video captions, lower energy comes with lower similarity to annotated events. These results, however, reflect measurements of GPU board energy for a single model on the H100. Whether 4-bit weights also raise energy per request under load remains open. Speed, memory and energy can each favor a different configuration. Energy per correct answer lets us compare pruning strategies and weight formats that meet the same accuracy target.

\section*{AI Usage Statement}
Claude and Codex assisted with experimental code, analysis, figures and manuscript preparation.

\bibliography{refs}
\end{document}